\documentclass[11pt,letterpaper]{article}
\usepackage[T1]{fontenc}
\usepackage{lmodern}
\usepackage[hmargin=0.92in,vmargin=0.75in]{geometry}
\usepackage{amsmath,amssymb,amsthm,booktabs}
\usepackage[hidelinks]{hyperref}
\usepackage{microtype}
\newtheorem{theorem}{Theorem}
\newtheorem{lemma}{Lemma}
\newcommand{\wt}[1]{w(#1)}
\newcommand{\budget}{\mathcal{O}^*}
\newcommand{\Z}{\mathbb{Z}}
\DeclareMathOperator{\supp}{supp}
\DeclareMathOperator{\dist}{dist}

\hypersetup{pdftitle={A Deterministic O*(2\string^(0.432838n)) Algorithm for Subset Sum with Distinct Subset Sums},
  pdfauthor={Jesus Salas},pdfsubject={Preliminary research note}}

\begin{document}
\begin{center}
  {\LARGE\bfseries\boldmath A Deterministic \(O^*(2^{0.432838n})\) Algorithm\\[3pt]
   for Subset Sum with Distinct Subset Sums\par}
  \vspace{0.6em}
  {\large Jesus Salas\textsuperscript{*}\par}
  \vspace{0.15em}
  {\normalsize Independent Researcher\par}
  {\small \href{mailto:jesus.salas@gmail.com}{\nolinkurl{jesus.salas@gmail.com}}\par}
  \vspace{0.3em}
  {\normalsize Preliminary research note\par}
\end{center}
\begingroup
  \renewcommand{\thefootnote}{\fnsymbol{footnote}}
  \footnotetext[1]{The author works for Microsoft. He conducted this research independently, outside the scope of his employment, on his own time and using personal hardware and software. The views expressed are his own and do not represent Microsoft Corporation.}
\endgroup

\begin{abstract}
Given \(n\) integers whose \(2^n\) subset sums are distinct and an arbitrary target \(t\), we give a deterministic algorithm that returns a subset summing to \(t\) or determines that none exists. Its worst-case running time is \(O^*(2^{0.432838n})\), including preprocessing, for both YES and NO instances. The algorithm gives each possible witness many signed representations. On a prefix of \(m\) items, it constructs one prime for which every Hamming sphere of radius \(j\) has masks in at least \(\binom{m}{j}/2\) distinct residue classes modulo that prime. A deterministic cover then retains a representation of every witness. Distinct subset sums give at most one left candidate per exact lookup, so exhausting the filtered lists settles absence within the same bound.
\end{abstract}

\section{Result and proof idea}

Subset Sum asks whether some of the input integers add to a given target. Meet-in-the-middle lists the sums of two halves and looks for a pair that adds to the target~\cite{HS}. Under the distinct-sums promise, every subset of a half gives a different key. An absent target supplies no witness at which the search can stop. We give a smaller exhaustive search for this case.

Let \(\wt{x}=\sum_{i=1}^n w_i x_i\) for a mask \(x\in\{0,1\}^n\). Write \(L\) for the total bit length of the integer weights and target, and \(\budget(f)\) for \(O(f\operatorname{poly}(L))\).

\begin{theorem}\label{thm:main}
If \(x\mapsto\wt{x}\) is injective on \(\{0,1\}^n\), there is a deterministic algorithm that, for any integer \(t\), returns the unique mask of sum \(t\) or reports that none exists. Its worst-case running time, including preprocessing for a single target, is \(\budget(2^{0.432838n})\).
\end{theorem}

\paragraph{Why the search is exhaustive.}
Our route to Hamming spheres began with the permutation graph of our earlier work~\cite[\S5]{SalasA}. Identifying ordered prefixes that select the same indices gives the directed Boolean hypercube, whose edges insert one item. The \(j\)th layer is the sphere of radius \(j\) about the empty mask. Looking for shared points across layers motivated us to translate that sphere by bitwise XOR with a hypothetical witness prefix \(z\). On \(m\) prefix items, each of the resulting \(K=\binom mj\) masks \(x\) gives a signed representation \(z=x+(z-x)\). Lemma~\ref{lem:prime} constructs one prime \(p\le K\operatorname{poly}(L)\) for which every such sphere occupies at least \(K/2\) residues, at cost \(\budget(3^m+K^2)\). A small set of residue classes keeps at least one representation of every possible witness. If the exact join finds no match among the retained candidates, the target is absent.

\paragraph{Relation to earlier work.}
Austrin, Kaski, Koivisto and Nederlof give a randomized algorithm with running time \(\budget(2^{0.3399n}B^4)\), where \(B\) is the largest number of subsets with any one sum~\cite{AKKN}. Their exponent is \(0.3399\) on the promise here, where \(B=1\). Li and Ye use binary and signed representations for unrestricted Subset Sum~\cite{LiYe}. Ye sharpens their randomized bound to \(O(2^{0.49998n})\) for inputs of total bit length \(2^{o(n)}\)~\cite[Corollary~13.12]{Ye26}. Jain also uses spheres about prefix centres and deterministically selects a collision-bounded prime. His prime bounds use the distinct-sum count of a block or a threshold on that count~\cite[Stages 2 and 4]{Jain}. We use Li and Ye's representations and Jain's cover of residue-support translates. Our prime is sized, up to polynomial factors, to a single small sphere and preserves at least half its masks as distinct residues simultaneously for every centre. This permits radius \(\lfloor0.268m\rfloor\). Together with the exact join that exploits injectivity, it gives the stated deterministic exponent.

\paragraph{Cost model.}
We use a random-access model that charges bit complexity for arithmetic. Operations on records, counters and addresses of \(O(L)\) bits cost \(\operatorname{poly}(L)\). On \(b\)-bit operands, deterministic exact multiplication and quotient with remainder cost \(\widetilde O(b)=O(b\operatorname{polylog}(b+2))\) bit operations, using Harvey and van der Hoeven's multiplication bound and Newton reciprocal iteration~\cite{HVH,BZ}. The logarithms of the buffer sizes below are \(O(L)\), so these polylogarithmic factors fit in \(\budget\).

\section{Multiple representations of one witness}\label{sec:representations}

Partition the items into a prefix \(P\) of size \(m\) and two outside blocks \(A,B\) of sizes \(\ell,n-m-\ell\). Fix a radius \(j\) and let \(K=\binom{m}{j}\). The two kinds of records are
\[
\begin{array}{ll}
\text{left}  &(x,a)\in\{0,1\}^{P}\times\{0,1\}^{A},\\
\text{right} &(d,b)\in\{-1,0,1\}^{P}\times\{0,1\}^{B},
                   \quad |\supp(d)|=j.
\end{array}
\]
Their exact keys are \(\wt{x}+\wt{a}\) and \(\wt{d}+\wt{b}\), respectively. A match requires the keys to sum to \(t\) and the prefix \(x+d\) to be binary. The latter check requires \(x_i=1\) at the minus positions and \(x_i=0\) at the plus positions. It takes polynomial time on the two masks, and the accepted pair gives the witness \((x+d,a,b)\).

For example, suppose a witness uses the first and third items of a three-item prefix. At radius one, the left record can use just the first item and let the right record add the third. It can use just the third and add the first, or use all three and remove the second. All three left masks have different sums, and each signed correction recovers the same witness prefix.

For any witness \((z,a,b)\), each vector \(x\) at distance \(j\) from \(z\) gives the valid representation \(d=z-x\). There are exactly \(K\) such choices. Its possible left residues modulo a prime \(p\) form a translate, by \(\wt{a}\), of the radius-\(j\) sphere support
\[
S_z(p)=\{\wt{x}\bmod p:\dist(x,z)=j\}.
\]
The algorithm constructs a small set \(R\subseteq\Z/p\Z\) intersecting every translate of every \(S_z(p)\). It then only needs left keys in \(R\) and right keys in \(t-R\). Any rotation of \(R\) retains the same guarantee.

\section{A prime sized to one layer}\label{sec:prime}

\begin{lemma}\label{lem:prime}
For every \(1\le j\le m/2\), one can deterministically find a prime \(p\) with \(K/2\le p\le K\operatorname{poly}(L)\) for which \(\lvert S_z(p)\rvert\ge K/2\) for every centre \(z\). Finding the prime takes \(\budget(3^m+K^2)\) time.
\end{lemma}

\begin{proof}
Take a nonzero ternary difference \(e=x-y\) of two masks on \(P\). On the \(u\) positions of its support, the two masks differ, so their respective distances from any centre contributed there add to \(u\). Off the support the masks agree. Both masks can lie in the same radius-\(j\) sphere only if \(u=2r\) and each mask differs from the centre at exactly \(r\) positions on the support. For any fixed \(e\) and centre, this leaves at most
\[
W_{2r}=\binom{m-2r}{j-r}
\]
ordered pairs realizing \(e\). For \(1\le r\le j\le m/2\) this weight is positive. All the nonzero ternary differences under consideration have \(\wt{e}\ne0\) by injectivity.

For a prime \(p\), let \(\nu_p(v)\) denote its valuation on the positive integer \(v\). The score
\[
D(p)=\sum_{r=1}^{j} W_{2r}
          \sum_{e:\,|\supp(e)|=2r} \nu_p\!\bigl(\lvert\wt{e}\rvert\bigr)
\]
upper-bounds the number of ordered pairs of distinct masks in any one sphere that collide modulo \(p\). The weights in this sum have total at most \((m+1)K^2\). Indeed,
\[
\binom m{2r}\binom{2r}r\binom{m-2r}{j-r}
 = K\binom jr\binom{m-j}r.
\]
Since \(2^{2r}\le(2r+1)\binom{2r}r\), one obtains the total bound by summing over \(r\) and using \(\sum_r\binom jr\binom{m-j}r=K\).

Let \(\beta=O(L)\) be any positive integer with \(\lvert\wt{e}\rvert<2^\beta\) for every difference, which we can compute from the largest input bit length and \(m\). Take \(X=2^a\) with \(a\ge12\), put \(Q=2^{\lceil a/2\rceil}\), and test the primes in \([Q,X]\).
The middle binomial coefficient \(\binom{X}{X/2}\) is at least \(2^X/(X+1)\). The exponent of a prime \(q\le X\) in this coefficient is
\[
\sum_{i\ge1}\bigl(\lfloor X/q^i\rfloor-2\lfloor (X/2)/q^i\rfloor\bigr).
\]
Evaluating the factorial valuations by counting multiples gives the displayed formula. Each term is zero or one, so the prime power contributed by \(q\) is at most \(X\). Consequently \(\pi(X)\ge (X-\log_2(X+1))/a\). Discarding primes below \(Q\) leaves at least \(X/(4a)\) candidates, since \(\log_2(X+1)\le X/4\) and \(2aQ\le X\) for \(a\ge12\). The latter inequality holds at \(a=12,13\) and propagates in steps of two.

For any nonzero difference, its total valuation over these candidates is at most \(\beta/\log_2 Q\le 2\beta/a\), since the product of the corresponding prime powers divides \(\lvert\wt{e}\rvert\). Together with the total weight bound, this gives average score at most \(8(m+1)\beta K^2/X\). Choose the least power of two \(X\) at least \(\max(4096,8(m+1)\beta K)\). A passing prime exists in this pool. Sieve by marking multiples of divisors \(d\ge2\) in dyadic blocks. The block \(2^k\le d<2^{k+1}\) uses at most \(2^{a-k}\) attempts per divisor, discarding marks beyond \(X\). This uses at most \(aX\) attempts. In particular \(X=O((m+1)\beta K+4096)\).

Enumerate the ternary vectors directly. Each is the difference of its positive-position and negative-position masks. Form \(F_{2r}\), the product of all \(\lvert\wt{e}\rvert\) of support size \(2r\), by a binary product tree. The factors have total bit length \(O(3^m\beta)\) over all \(r\). For each \(r\), compute all remainders of \(F_{2r}\) modulo the prime powers
\[
p^{\lfloor K/W_{2r}\rfloor+1}
\]
using a product tree of the moduli and a downward remainder pass. Reduce \(F_{2r}\) at the root, then reduce each parent remainder modulo each child product. A zero remainder rejects the prime because this group's score contribution exceeds \(K\). Otherwise the remainder has the same valuation as \(F_{2r}\). Binary search on the exponent tests divisibility by \(p^i\) in \(O(\log(K+1))\) steps, using repeated squaring and exact division. The prime score is the sum of the group valuations with their weights.

The combined leaf modulus bit length for a group is \(O(X(K+1)\log X)=\budget(K^2)\). Each product-tree level has at most the combined leaf bit length up to a constant factor. Each downward remainder is used at most twice, and the root reduction additionally reads \(F_{2r}\). The bit lengths in each valuation search are bounded by the leaf modulus length up to a constant factor. The number of groups and the tree depths fit in \(\operatorname{poly}(L)\). Thus building the trees, testing the valuations, and sieving and scanning the score array together take \(\budget(3^m+K^2)\) time. \cite{HVH,BZ,FLINT}

For a passing prime let \(c_u\) be the number of masks in the sphere with residue \(u\). Then \(\sum_u c_u^2=K+\sum_u c_u(c_u-1)\le2K\). Cauchy--Schwarz gives \(p\ge\lvert S_z(p)\rvert\ge K^2/(2K)=K/2\).
\end{proof}

\section{Deterministic residue cover and exact join}

\paragraph{Cover construction.}
For each centre \(z\), enumerate its \(K\) radius-\(j\) masks directly by keeping or flipping each prefix bit with the required remaining radius. Tally their residues in an array and retain the occupied classes. Including initialization, this takes \(\budget(2^m(K+p))\) time.

Let \(U_z(y)\) indicate that shift \(y\) for centre \(z\) is uncovered. Starting with all shifts uncovered, the gain at residue \(r\) is
\[
\sum_z\sum_{y\bmod p}U_z(y)\,\mathbf 1_{S_z(p)}(r-y).
\]
If \(U\) pairs remain uncovered, averaging this sum over \(r\) gives gain at least \(Ud/p\), where \(d=\lfloor K/2\rfloor\ge K/3\) for \(K\ge2\). Choose a maximum-gain residue, breaking ties by least residue, and stop when \(U=0\). After \(k\) selections at most \(2^mp(1-d/p)^k\) pairs remain. Put \(\tau=\lfloor p/d\rfloor+1\) and \(e=m+\lceil\log_2 p\rceil+1\). The first two terms of \(p^\tau=((p-d)+d)^\tau\) give \(2(p-d)^\tau\le p^\tau\), since \(\tau d\ge p-d\). Thus every \(\tau\) rounds halve the bound, and \(\tau e\) rounds suffice because \(2^mp<2^e\).

For each centre, compute the gains by one packed cyclic convolution of its support and pending shifts. Choose a power-of-two base above the product of the coefficient sums. Multiply the packed integers and add coefficients whose exponents agree modulo \(p\). The cover digits use \(O(\log(p+1))\) bits. After choosing a residue, filter each pending list by probing its support array. Each round costs \(\budget(2^m p)\) with fast integer multiplication, so \(p/K\le\operatorname{poly}(L)\) gives \(\budget(2^m K)\) time for the full cover. \cite{HVH}

\paragraph{Balancing and filtering.}
Before filtering there are \(2^{m+\ell}\) left records and \(K2^j2^{n-m-\ell}\) right records. Set \(h=\log_2 K\). The real balancing point is
\[
\ell_*=\tfrac12(n-2m+h+j).
\]
The conditions \(m\le n/4\), \(j\le m/2\), and \(h\le m\) give \(0\le\ell_*\le n-m\). Take \(\ell=\lfloor\ell_*\rfloor\) by using the bit length of \(K2^{n-2m+j}\), so the two raw counts differ by at most a factor of four.

Split \(P,A,B\) into nearly equal halves and enumerate the partial lists. On the right, enumerate the signed supports of size at most \(j\) and their signs. For each join use digit \(2pk+v\) for residue \(v\) and nonzero count \(k\), taking \(k=0\) on the left. Use a power-of-two base above \((I+1)(O+1)\), where \(I,O\) are the two partial-list lengths. The product coefficients count pairs by their total rank and ordinary residue sum. The stride \(2p\) prevents a residue sum from changing the rank. Add digits \(2pj+r\) and \(2pj+r+p\) for the right histogram at residue \(r\), using rank \(0\) on the left. Thus both histograms use one integer product each. Balanced packing and unpacking process linear bit capacity per tree level, with \(O(\log((j+1)p))\) levels. Table construction adds \(\budget(p)\) work to tallying the partial lists when multiplication uses fast integer arithmetic.

For a given target, use those histograms to choose the rotation of \(R\) that minimizes the total number of kept records across the two lists. Under a uniform rotation, every record survives with probability \(|R|/p\). The minimizing rotation has total no larger than this average. The surviving combined size is therefore
\[
\budget\!\left(2^{n/2} \sqrt{\frac{2^j}{K}}\right).
\]
The rotation scan charges \((p+1)(|R|+1)\) candidate steps and histogram accesses combined, including its initial score. It retains the least shift on ties. Index one partial list on each side in a binary trie with buckets at its leaves. A record of residue \(v\) and nonzero count \(k\) uses key \(kp+v\). Take \(k=0\) on the left. On the right, probe the complementary count \(j-k\). For each record in the opposite partial list, probe the bucket for each complementary residue. Each pair visited inside a bucket directly emits one kept record. If the indexed and probing lists have lengths \(I\) and \(O\), the number of allowed residues is \(r\), and the join emits \(H'\) records, the instrumented join uses at most
\[
(d+1)I+O+(d+4)Or+2H'
\]
visits for trie depth \(d=\lceil\log_2((j+1)p)\rceil\) on the right and \(d=\lceil\log_2 p\rceil\) on the left. Residue and rank computations use polynomial work per indexed record or query.

\paragraph{Witness and NO answers.}
Merge-sort the kept left records by exact integer key and store them in an array. For each right key \(q\), binary-search for \(t-q\). Injectivity on \(P\cup A\) gives at most one candidate. Check its signed prefix bits and return the reconstructed mask on success. Every witness has a representation in the rotated cover, so exhausting the scan certifies a NO. For \(L\) kept left rows, \(R'\) kept right rows, and \(d=\lceil\log_2(L+1)\rceil\), the counted work is at most \((3d+2)L+(d+m+4)R'\).

\section{Time bound}\label{sec:bound}

Set \(s=67/250\), \(\alpha=117709/500000\), \(m=\lfloor\alpha n\rfloor\), and \(j=\lfloor sm\rfloor\). For bounded small \(n\) with \(j=0\), use ordinary enumeration. Otherwise put \(q=j/m\). Among the \(m+1\) terms of the binomial distribution with parameter \(q\), the term at \(j\) is maximal, by the ratio of consecutive terms. Hence
\[
\frac{1}{m+1}\le \binom mj q^j(1-q)^{m-j}\le1.
\]
It follows that \(mH_2(q)-\log_2(m+1)\le h\le mH_2(q)\). Since \(j\ge1\) and \(sm<j+1\le2j\), we have \(s/2\le q\le s\). On this interval \(0\le H_2'(q)=\log_2((1-q)/q)\le3\), using \(q\ge1/8\). With \(0\le m(s-q)<1\), this gives \(\lvert h-mH\rvert\le\log_2(m+1)+3\) for \(H=H_2(s)\).

The largest left partial list has \(2^{(m+\ell)/2+O(1)}\) records, so its size is \(\budget(2^{n/4+(H+s)m/4})\). Each signed half-prefix has at most \(2^{m/2+j+O(1)}\) possibilities, by choosing a support in the half and assigning at most \(j\) signs. The outside half contributes at most \(2^{(n-h-j)/4+O(1)}\), from \(n-m-\ell=(n-h-j)/2+O(1)\). This bounds a right partial list by \(\budget(2^{n/4+(1/2+3s/4-H/4)m})\). Their enumeration costs at most a polynomial factor more than their sizes. Sorting the kept left records and doing one binary search for each kept right record also costs at most a polynomial factor per kept record.
\begin{center}
\begin{tabular}{@{}lcc@{}}
\toprule
Stage & Exponent in \(n\) & Upper bound \\
\midrule
Prime selection & \(\alpha\max\{\log_2 3,2H\}\) & \(0.394834\) \\
Sphere supports and residue cover & \(\alpha(1+H)\) & \(0.432835\) \\
Left partial lists & \(1/4+\alpha(H+s)/4\) & \(0.315128\) \\
Right partial lists & \(1/4+\alpha(1/2+3s/4-H/4)\) & \(0.365674\) \\
Kept records and exact join & \(1/2-\alpha(H-s)/2\) & \(0.432838\) \\
\bottomrule
\end{tabular}
\end{center}
The additional \(\budget(p)\) histogram and rotation costs fit under the cover row. Bucket setup and probes fit under the partial-list rows, and output visits fit under the kept-record row. The numerical inequalities follow from \(0.83858009999548 < H < 0.83858009999549\) and \(3^{200}<2^{317}\). The entropy interval follows by summing the first 128 terms of \(\ln x = 2\sum_{i\ge0} y^{2i+1}/(2i+1)\), where \(y=(x-1)/(x+1)\), and bounding the remaining tail by \(2y^{257}/(257(1-y^2))\) for \(x=1/s,1/(1-s),2\). All stages run sequentially. Summing their costs yields \(\budget(2^{0.432838n})\), proving Theorem~\ref{thm:main}.

\paragraph{A weaker promise for the prose proof.}
For the partition chosen by the algorithm, the same analysis gives the time bound if subset sums are distinct on \(P\cup A\). The prime argument uses injectivity on \(P\) to exclude zero ternary differences. The exact join uses injectivity on \(P\cup A\) to give at most one left record per key. The cover and rotation still preserve a representation of every witness. Under this promise a YES answer returns a witness, and several full-input witnesses may exist. The Lean theorem retains the full-input promise.

\section{Scope of the Lean verification}

The solver and arithmetic modules in \texttt{Lean/} use Lean and Mathlib v4.28.0. The separate bridge uses Lean and Mathlib v4.34.1 to import the pinned multiplication proof \cite{LeanMul}. The script \path{LeanBridge/prepare_solver.py} copies both modules into the bridge build. It applies 13 proof-compatibility edits to \texttt{DistinctSums.lean} and two to \texttt{Arithmetic.lean}.

\paragraph{Checked result.}
For a list of \(n\) integers with distinct subset sums, \path{solve_draft_spec} proves that the executable returns the unique original-position witness mask or reports that none exists. \path{run_draft_ram_value} identifies the value of the recorded RAM execution with that executable. The runtime theorem \path{upstream_word_solver_exponent} supplies a verified multiplication and quotient-with-remainder backend, discharges the arithmetic allowance, and bounds the cost of the recorded execution by
\[
  O\!\left(W\,\operatorname{poly}(L)\,2^{0.432838n}\right).
\]
Here \(W\ge 1\) is the tariff per ordinary word operation. Taking \(W\) polynomial in \(L\), as in the model for Theorem~\ref{thm:main}, gives the same \(\budget(2^{0.432838n})\) exponent.

\paragraph{Arithmetic and model.}
The reusable Lean interface accepts a certified deterministic exact multiplier with a quasi-linear tariff in the operand width. Lean proves that exact Newton quotient with remainder adds at most one logarithmic factor and that the logarithm of the solver's reachable arithmetic capacity is polynomial in \(L\). The bridge instantiates the interface from the upstream multi-stack machine proof. With logarithmic-width address charges, the chosen tariffs are \(O(b\log^2(b+2))\) for multiplication and \(O(b\log^3(b+2))\) for division on \(b\)-bit operands.

The mixed-level RAM trace charges ordinary word blocks at \(W\) per operation and charges linear-width operations and multiword arithmetic separately. The split, record generators, rotation scan, bucket joins, and exact lookup enter the trace through counters attached to the functional algorithms. The trace also uses explicit charges, for example \((4m+6)3^m\) for ternary-direction enumeration at a prime-scoring level and \(2^a+1\) as part of that level's score-array charge. Lean checks the counter bounds and their sum. The prose algorithms justify using these counters and formulas to account for ordinary work and charging each ordinary operation at a polynomial word tariff.

The arithmetic bridge uses canonical least-significant-bit-first buffers and finite precomputed control tables for the fixed multiplier. It verifies the compiled multiplication word blocks and their binary input and output. It verifies division through the counted Newton routine. Native extraction and lowering the whole solver to a single RAM instruction array are outside the scope of this verification.

\paragraph{The proof chain.}
\begin{itemize}
\raggedright
\item \path{buildDraftSplit} and \path{build_draft_split_contract} compute and certify the rounded split from the raw input. \path{solve_draft_spec} checks witness reconstruction in the original order and the equivalent NO condition, including the small-input branch.
\item Executable stage proofs discharge the work contracts. They include \path{executable_prime_stage_contract} for prime choice, \path{greedy_hamming_cover_work} for cover construction, and \path{packed_bucket_runtime_envelope} for exact histogram prices and the kept-row budget. \path{solve_draft_counted_exponential} combines the stage bounds and the entropy estimate for the raw-input solver.
\item \path{run_draft_ram_charges} bounds the ordinary-work and arithmetic-capacity totals by their ledgers. \path{run_draft_ram_exponential} derives the trace-cost bound from that accounting and an arithmetic allowance.
\item \texttt{Arithmetic.lean} proves \path{karatsuba_correct} and \path{newton_quot_rem_correct} and their cost bounds. \texttt{WidthBudget.lean} bounds the logarithm of the reachable capacity and converts a quasi-linear multiplier tariff to a polynomial allowance. The upstream bridge supplies that tariff for the \(0.432838\) result.
\end{itemize}

\paragraph{Reproduction.}
The companion GitHub repository~\cite{SalasLean} will host the Lean sources and build scripts when the note is posted.
The pinned local build and theorem import completed on December 6, 2026. The transitive axiom audit reports \texttt{propext}, \texttt{Classical.choice}, and \texttt{Quot.sound}. The targeted replay \texttt{lake env leanchecker UpstreamProof} also passed with the imports loaded. To check the original solver and arithmetic modules, run \texttt{lake build} from \texttt{Lean/}. To build the bridge and import the upstream proof, run \texttt{bash LeanBridge/check.sh full WORK\_DIRECTORY} from the study directory, using a separate build directory. The bridge README records the scope and toolchain pins.

At the original split \(m=\lfloor0.235418n\rfloor\), the verified Karatsuba backend yields an aggregate upper-bound exponent of about \(0.686\) when its width-dependent allowance is substituted into the solver ledger. The separate retuned Karatsuba certificate checks the stage exponents and rounding for \(m=\lfloor0.1684n\rfloor\), which give an \(O^*(2^{0.452n})\) stage estimate. The checked executable runtime theorem uses the original split.

\section{Preliminary checks}

The separate prototype uses the same weighted modulus certificate and exact keyed join, with a narrower prime search and a bitset cover tuned for small moduli. Its audit checked 588 prime-score calculations against independent valuations and exhaustive sphere collision counts. The pilot batches each have 32 items of 57 bits, two YES targets and two adjacent NO targets. A separate collision audit certified the full distinct-sums promise. All answers agreed with the factored meet-in-the-middle control.

\begin{center}
\begin{tabular}{@{}lrrrrr@{}}
\toprule
Batch & Prime & Score & \(\min_z |S_z(p)|/K\) & Prototype work & Factored MITM \\
\midrule
Seed 0 & 41 & 16 & \(16/21\) & 859,479 & 1,127,171 \\
Seed 1 & 37 & 20 & \(16/21\) & 804,633 & 1,042,066 \\
\bottomrule
\end{tabular}
\end{center}

Work totals include generation, setup and search, with setup charged once per batch. The prime stage uses an operand-bit-volume proxy and the rest uses record and operation counts. The measured comparison is between these implementations on two finite batches. The worst-case bound follows from the prime, cover and exact-join analysis above.

In the experimental directory, \texttt{representation\_prime\_score.py} contains the prime audit and the rational exponent check. Its scale run uses \texttt{Evidence/lattice-scale-inputs.jsonl} as input and writes \texttt{Evidence/representation-prime-score.tsv}. The factored control is recorded in \texttt{Evidence/lattice-scale-baseline.tsv}.

\section{Conclusion}

For Subset Sum with distinct subset sums, the deterministic algorithm takes \(O^*(2^{0.432838n})\) time, including preprocessing and search, on both YES and NO instances. A single prime supports a residue cover for every possible witness prefix, and injectivity of the sum map bounds the work of exact verification. Retaining the same exponent when sums collide is an open question for this approach.

Further improvements for the distinct-sums promise are in preparation.

\paragraph{AI assistance.}
The author used OpenAI Codex to explore algorithms, implement experiments, develop the Lean formalization, and prepare the manuscript. Anthropic's Claude Code provided technical advice during the project.

\end{document}